\RequirePackage{fix-cm}
\documentclass[12pt]{article}
\usepackage{xcolor}
\usepackage[round]{natbib}
\usepackage{amsmath,amsthm,amsfonts,amssymb,bm}
\usepackage{graphicx,booktabs,multirow,enumitem,geometry,setspace}
\usepackage{tikz}
\usetikzlibrary{arrows.meta,positioning,decorations.pathreplacing}
\usepackage{float}
\usepackage[T1]{fontenc}
\usepackage{lmodern,microtype}
\usepackage[colorlinks=true,allcolors=blue,bookmarksnumbered=true]{hyperref}
\newtheorem{theorem}{Theorem}

\newtheorem{remark}{Remark}
\theoremstyle{definition}
\newtheorem{assumption}{Assumption}
\newcommand{\E}{\mathbb E}
\newcommand{\ind}{\mathrel{\perp\!\!\!\perp}}
\newcommand{\pre}{\mathrm{pre}}
\newcommand{\myWset}{\mathcal W}
\newcommand{\R}{\mathbb R}
\allowdisplaybreaks[1]
\title{Post-Deployment Causal Monitoring of Healthcare AI}
\author{
	\fontsize{13.6}{16}\selectfont Xu Shi$^1$, Jean Feng$^{2,3}$, Fan Xia$^2$,
	Augusto Garcia-Agundez$^4$, Chixiang Chen$^5$,\\
	\fontsize{13.6}{16}\selectfont Chuan Hong$^6$, Qi Long$^7$,
	Eric Tchetgen Tchetgen$^{7,8}$, Greta Branford$^9$\\[0.5em]
	\begin{minipage}{.95\textwidth}
		\centering
		\setstretch{1}
		\fontsize{10}{12}\selectfont
		$^1$Department of Biostatistics, University of Michigan\\
		$^2$Department of Epidemiology and Biostatistics, University of California, San Francisco\\
		$^3$UCSF-UC Berkeley Joint Program in Computational Precision Health\\
		$^4$Division of Rheumatology, Department of Medicine, University of California, San Francisco\\
		$^5$Department of Epidemiology and Public Health, University of Maryland School of Medicine\\
		$^6$Department of Biostatistics and Bioinformatics, Duke University\\
		$^7$Department of Biostatistics, Epidemiology and Informatics, University of Pennsylvania\\
		$^8$Department of Statistics and Data Science, The Wharton School, University of Pennsylvania\\
		$^9$Department of Internal Medicine, University of Michigan Medical School
	\end{minipage}
}
\date{}
\newcommand{\runhead}[1]{\par\addvspace{5pt}\noindent\textbf{#1}\enspace}
\begin{document}
	{\setstretch{1.12}\setlength{\tabcolsep}{0pt}\maketitle}
	\vspace{-0.75cm}
	\begin{singlespace}
		\begin{abstract}
			Artificial intelligence (AI) is transforming healthcare, yet evaluating its safety and effectiveness after deployment remains challenging. When outcomes change, a critical question is whether these changes are attributable to AI itself or to the populations, clinicians, and environments in which it operates. This causal question presents three challenges. First, AI tools are rolled out gradually across clinicians, leaving no suitable untreated controls. Second, AI use is rarely binary: clinicians vary substantially in their intensity of use. Third, latent clinician-specific time trends may influence both AI use and outcomes, introducing unmeasured confounding that undermines conventional methods. We introduce a proximal causal inference framework for post-deployment AI monitoring. For each clinician who adopts AI, we construct a synthetic control to estimate what their outcome would have been without AI, using other clinicians' outcomes as proxies for unmeasured confounders. We use the observed outcomes of clinicians who rarely use AI to approximate their own untreated outcomes and derive bounds on the resulting approximation error. We also establish conditions for exact identification even after all clinicians adopt AI, regardless of their intensity of use. Applying our framework to ambient AI scribes at Michigan Medicine, we estimated a reduction of 51 seconds in electronic health record (EHR) time per visit, with no significant change in weekly visits or total weekly EHR time. In a held-out pre-adoption period, we found evidence of bias in synthetic controls constructed from clinicians who never adopted AI and in conventional methods, whereas all confidence intervals included zero with our approach.
		\end{abstract}
	\end{singlespace}
	\clearpage
	
	\section{Introduction}\label{sec:intro}
	Artificial intelligence (AI) is rapidly entering healthcare. As of September 2026, the U.S. Food and Drug Administration (FDA) had authorized more than 1,600 AI-enabled medical devices \citep{FDA_AI_Enabled_Devices_2026}. Many other AI applications, including ambient AI scribes intended solely to assist with clinical documentation, may fall outside FDA regulation, which leaves health systems responsible for evaluating and monitoring their impact in routine clinical practice \citep{poon2025adoption}.
	Even among FDA-authorized AI-enabled medical devices, much of the available evidence comes from pre-deployment studies in which researchers train models and evaluate their performance. As many such devices are approved or	cleared without clinical trials, evidence of their clinical impact after deployment remains limited \citep{windecker2025generalizability}.
	
	These regulatory and evidence gaps highlight the need for post-deployment monitoring of healthcare AI \citep{keyes2026monitor}.  Such monitoring is particularly important because the effects of AI may evolve over time, depending on who uses it, for which patients, and how and when it is used \citep{finlayson2021clinician,feng2022clinical}. 
	An early evaluation may also miss benefits that emerge as users gain experience or potential harms such as a decline in endoscopists' unassisted detection rates after repeated AI use \citep{budzyn2025endoscopist}.

	In this paper, we develop a framework for \textit{post-deployment causal monitoring}, defined as the ongoing assessment of the causal impact of AI use on healthcare delivery and patient outcomes.
	Causal monitoring complements conventional approaches to monitoring model performance drift, which typically assess changes in how well an AI
	system performs its intended task by comparing observed	performance metrics over time \citep{keyes2026monitor}.

	However, the real-world impact of an AI system may change even when its technical performance remains stable. In addition, changes in patient populations, clinician behavior, or clinical settings may affect both the outcomes and the AI use. Consequently, changes in observed outcomes	may not be directly attributed to the AI tool itself \citep{Singh2024-np, Singh2025-mu}.
	Post-deployment monitoring thus poses a recurring causal question: For the same individual at the same point in time, how would the outcome under actual AI use compare with the expected outcome that would have occurred under no AI use at that time?

	\subsection{Motivating example: ambient AI scribes}\label{sec:example}
	A motivating example is ambient AI scribes, which record the conversation during a patient visit and generate a draft clinical note that is reviewed and edited by the clinician before becoming part of the patient's electronic health record (EHR). Health systems are investing in ambient AI scribes to reduce documentation burden \citep{saag2019pajama,harry2021task,tierney2024ambient}, and they want to know whether these tools reduce the time clinicians spend in the EHR (referred to as EHR time) and, if so, whether these time savings persist as patterns of use evolve in routine clinical practice.
	
	Previous studies have documented substantial heterogeneity in use and have evaluated their effects on documentation time, clinician well-being, and productivity in randomized trials \citep{ambienttrial,afshar2025pragmatic} and in observational comparisons of adopters with concurrent non-adopters \citep{rotenstein2026changes,holmgren2026ambient}. 
	However, a simple pre- versus post-adoption comparison is subject to bias because EHR time may vary over time due to changes in patient volume, health policies, and clinical workflows, even in the absence of AI. Similarly, comparisons between adopters and non-adopters, including difference-in-differences analyses, may be biased if the two groups differ systematically in factors that influence their outcome trends, such as documentation habits, technological proficiency, patient complexity, and underlying documentation burden. Many of these factors are either not routinely measured or not accessible to researchers due to clinician privacy concerns.
	
	Post-deployment causal monitoring of the clinical impact of AI scribes therefore  asks a counterfactual question week by week: how much time would clinicians have spent working in the EHR had they not used AI that week, compared with the time they spent under their actual AI use?
	
	\subsection{Challenges and contributions}\label{sec:challenges}
	The ambient AI scribe example illustrates three challenges that are common to the post-deployment monitoring of healthcare AI.
	
	\emph{Challenge 1: vanishing controls suitable for comparison.}  A distinctive challenge in AI monitoring is the lack of suitable control units. Health systems need to know whether	the benefits of AI persist long after rollout is complete. However, researchers often have access to de-identified EHR data from only a single healthcare system that has committed to enterprise-wide AI adoption. As the AI tool is rolled out in a staggered, nonrandomized fashion, the pool of not-yet-treated clinicians shrinks and may eventually disappear. Even when some clinicians never adopt AI (never-adopters), they may differ systematically from adopters in ways that are not captured by the available data. In our application,	for example, early AI licenses were scarce and preferentially allocated to clinicians with heavy workloads who opted in. Our analysis demonstrates the potential for bias when using never-adopters as controls, and the importance of methodology for evaluating and correcting bias  (Section~\ref{sec:validation}).
	
	\emph{Challenge 2: continuous exposure.} ``AI use'' is rarely a binary switch but instead reflects complex human-AI interactions. Clinicians vary substantially in how much they trust, query, edit, and act on AI outputs \citep{garcia2026framework}. One measurable aspect of these interactions is how often clinicians use AI, which may vary substantially across	clinicians and over time \citep{ma2025ambient,preiksaitis2026ambient,duggan2025clinician}. In our data, adopting clinicians used the ambient AI scribe in approximately 41\% of their visits during the final six months of follow-up, with this share ranging from 6\% to 74\% across departments.	A binary indicator of adoption would obscure this variation in AI exposure intensity.

	\emph{Challenge 3: clinician-specific latent trends.} Clinicians choose whether, when and how much to use AI, and factors such as staffing cycles, workflow changes and shifts in patient populations affect both AI use and clinical outcomes. These time-varying factors are rarely recorded in the EHR, and different clinicians may respond to them differently, giving rise to clinician-specific time trends. In our data, both a simple before-and-after comparison and a difference-in-differences analysis, neither of which accounts for such heterogeneity, failed a falsification test in a period before any AI use, when the true AI effect is known to be null (Section~\ref{sec:validation}).
	
	Existing methods address these challenges only in part.  Much of the literature on AI monitoring focuses on drifts in the \textit{observational} data distribution \citep{subasri2025detecting,zhou2026shifts,garcia2026framework}. More recent work has begun to integrate causal frameworks into AI monitoring. One line of work focuses on evaluating the algorithm's predictive performance in the presence of AI-induced confounding \citep{feng2024designing}. Classical difference-in-differences (DiD) with staggered adoption \citep{SunAbraham2021, CallawaySantAnna2021,rotenstein2026changes,dechaisemartin2026no} and conventional two-way fixed effects (TWFE) estimators rely on the parallel trends assumption which can be violated when latent time trends (e.g., staffing cycles, workflow changes, patient population shifts) interact with clinician-specific effects. Synthetic control (SC) methods \citep{abadie2003economic,abadie2010synthetic,abadie2015comparative} construct a weighted average of control units (referred to as an SC) to approximate the counterfactual outcome of a treated unit while accommodating latent time-varying factors and clinician-specific factor loadings, with recent extensions to settings with staggered adoption \citep{ben2022synthetic}. However, conventional SC methods often rely on linear models, %
	and generally require untreated controls at each time for which treatment effects are estimated. Once all units have adopted treatment, subsequent treatment effects, including those for the last-treated units, are generally unidentified without additional extrapolation or structural assumptions.

	Proximal causal inference (PCI) offers an alternative perspective \citep{Miao2018,tchetgen2020introduction}. In panel data settings, PCI leverages the outcomes of other units, referred to as \emph{donors}, as proxies for unmeasured confounders underlying clinician-specific time trends \citep{shi2021theory}. These proxies are divided into treatment- and outcome-confounding proxies.
	One can then leverage treatment-confounding proxies to assist in constructing a ``synthetic control'' of the treated unit defined in terms of a function of the outcome-confounding proxies often referred to as the \emph{bridge function} (see Assumption~\ref{ass:np4} in Section~\ref{sec:npid} for a formal definition). PCI has since been extended to longitudinal, survival, mediation, networks, and panel data settings, as well as test-negative designs
	\citep{ying2023proximal,dukes2023proximal,liu2022regression,egami2024identification,shi2021theory,hu2023using,li2024double,zhang2024identification,li2025regression,qiu2024doubly},
	and has proved useful in practice for vaccine effectiveness and safety
	\citep{li2024double,li2025zoster}, comparative effectiveness research
	\citep{li2025regression,linderman2026stereotactic}, and target trial
	emulation \citep{guo2026using}.
	
	The present work directly addresses challenges arising in the post-deployment monitoring of healthcare AI. We develop a proximal causal monitoring framework for AI tools that are rolled out gradually and used at varying intensities, in settings where suitable untreated controls may progressively vanish. 
	The framework builds on the proximal synthetic control approach of \cite{shi2021theory}, originally developed for a single treated unit with a binary intervention, and extends it to staggered adoption across many clinicians, time-varying treatment intensity, and monitoring without untreated controls. Although motivated by healthcare AI, the same problem arises whenever a technology or practice change is adopted gradually and at varying intensities within a system. Our contributions are as follows.
	\begin{itemize}[noitemsep]
		\item[(a)] \emph{Causal identification without  untreated controls.} We develop two approaches to continued monitoring after all clinicians have adopted AI and no untreated controls remain. 
		First, we establish conditions under which outcomes of clinicians who rarely use AI, referred to as \emph{low-dose donors}, can serve as approximate untreated proxies and bound the approximation error (Theorem~\ref{thm:npid}). 
		Second, we establish conditions under which a bridge for observed proxies yields exact identification without restricting donor dose (Theorem~\ref{thm:observed}). 
		Both results are nonparametric, requiring neither parallel trends nor a linear factor model. 
		We accommodate staggered adoption through {asymmetric proxy availability}, requiring treatment-confounding proxies only for pre-adoption bridge training. We further identify dose-specific effects under additional assumptions (Section~C of the Supplement).
		
		\item[(b)] \emph{Estimation and inference under staggered adoption.} Building on these identification results, we extend the estimation and inference framework of \cite{shi2021theory} to multiple treated clinicians with staggered adoption and potentially shared donors. We develop inference for aggregated effects and time-smoothed effect curves that accounts for bridge estimation uncertainty and dependence across time and clinicians.

		\item[(c)] \emph{Evidence on ambient AI scribes and validation.} We applied our methods to monitor clinicians who adopted ambient AI scribes at Michigan Medicine, the academic medical center of the University of Michigan. Using outcomes from low-dose donors extended monitoring of EHR time per visit by 22 weeks beyond the period supported by the untreated outcomes. Over the final 26 weeks, we estimated a reduction of 51 seconds in EHR time per visit, with no statistically significant change in weekly visits or total weekly EHR time. 
		In a held-out pre-adoption period, we found evidence
		of bias in synthetic controls constructed from clinicians who never
		adopted AI and in conventional methods, whereas all confidence intervals included zero with our approach.
	\end{itemize}
	The paper is organized as follows. Section~\ref{sec:setting} introduces the setting, estimands, and identification strategy. Section~\ref{sec:npid} presents nonparametric conditions for exact identification after donor adoption regardless of donor dose and bounds the approximation error when low-dose donors serve as approximate untreated controls. Section~\ref{sec:estimation} describes estimation and inference. Section~\ref{sec:application} presents our analysis of ambient AI scribes, and Section~\ref{sec:disc} concludes with a discussion. Proofs and additional empirical results are provided in the Supplement.
	
	\section{Setting, notation, and estimands}\label{sec:setting}
	\subsection{Notation}
	We study post-deployment monitoring of an AI system rolled out to individual clinicians over calendar time. Let $\mathcal N=\{1,\ldots,N\}$ be a set indexing $N$ clinicians and let $t=1,\ldots,T$ index calendar time (e.g., weeks in our ambient AI scribe application). Let $j\in\mathcal N$ denote the clinician under study, hereafter referred to as the \emph{focal clinician}. Let $S_j$ denote the time of first AI use, with $S_j=\infty$ if AI use is not observed. Let $A_{jt}\in[0,1]$ denote a \emph{continuous dose} defined as clinician $j$'s standardized AI utilization intensity at time $t$. Thus $A_{jt}=0$ pre-adoption ($t<S_j$), and $A_{jt}$ may vary over time post-adoption ($t\ge S_j$). In our application, $A_{jt}$ estimates the proportion	of visits in which clinician $j$ uses an ambient AI scribe.
	
	The potential outcome $Y_{jt}(a)$ denotes the outcome that would be observed had clinician $j$'s dose level been set to $a\in[0,1]$ at time $t$, holding all other clinicians' doses at their observed values. The observed outcome $Y_{jt}=Y_{jt}(A_{jt})$ by consistency, i.e., we only observe the outcome under the observed dose. Outcomes are measured at clinician level, and can be a summary statistic aggregated over all patients treated by clinician $j$ in period $t$ (e.g., mean EHR time per visit). Let $U_t$ denote a vector of shared, time-varying latent factors that influence both AI use and the outcome, potentially giving rise to unmeasured confounding.	Clinicians may respond differently to these factors. %
	To simplify notation, we suppress measured covariates $X_{jt}$, which may vary across clinicians and over time. Throughout, the identification assumptions are understood to hold conditional on $X_{jt}$, and the bridge function takes $X_{jt}$ as an additional argument.

	\subsection{Estimand}
	Our primary causal estimand compares clinician $j$'s mean outcome under actual AI use with the mean outcome had clinician $j$ used no AI at calendar time $t$ post-adoption:
	\begin{equation}\label{eq:att-marginal-dose}
		\tau_{jt}=\E\{Y_{jt}(A_{jt})-Y_{jt}(0)\}.
	\end{equation}
	By consistency \citep{hernan2020causal}, $\E\{Y_{jt}(A_{jt})\}=\E(Y_{jt})$ is the mean outcome under the natural course. The expectation is with respect to the stochastic process for the specified clinician at time $t$, not with respect to a population of clinicians. 
	This is a panel-data analogue of the population intervention effect of \cite{hubbard2008population}. 
	To see its relationship to the average treatment effect on the treated (ATT), suppose $A_{jt}$ is binary, then $\tau_{jt}=\Pr(A_{jt}=1)\E\{Y_{jt}(1)-Y_{jt}(0)\mid A_{jt}=1\}$.
	When $A_{jt}=1$ almost surely, this reduces to the usual unit-specific ATT for binary treatment. %
	
	One may alternatively be interested in the dose-specific ATT, $\E\{Y_{jt}(a)-Y_{jt}(0)\mid A_{jt}=a\}$, for $a>0$. While identification of  $\tau_{jt}$ only requires recovery of the marginal mean of $Y_{jt}(0)$,  identification of the dose-specific ATT requires recovery of its conditional mean given the actual dose. We focus on the former in the main text, and provide the additional assumptions needed for the latter in Section~C of the supplement.
	
	The clinician- and time-specific causal effects $\tau_{jt}$ can be aggregated at different levels (e.g., department or hospital) over any monitoring window $\mathcal T$. Let $\mathcal T_j$ denote the eligible post-adoption weeks for clinician $j$ within $\mathcal T$, and let $\mathcal J_{\mathcal T}$ denote the set of clinicians in the department or hospital who contribute at least one such week. The department- or hospital-level time-window average effect is
	\begin{equation}\label{eq:window-pop}
		\bar\tau_{\mathcal T}=\frac{1}{|\mathcal J_{\mathcal T}|}\sum_{j\in\mathcal J_{\mathcal T}}\frac{1}{|\mathcal T_j|}\sum_{t\in\mathcal T_j}\tau_{jt}.
	\end{equation}
	Here we weight clinicians and weeks equally. Alternatively, clinicians could be weighted by their pre-adoption average weekly visits to reflect workload differences.

	Hereafter we focus on a focal clinician $j\in\mathcal N$ treated at $S_j$ and the identification and estimation of $\E\{Y_{jt}(0)\}$, unless aggregation over clinicians is explicitly specified.
	
	\subsection{Overview of identification strategy}\label{sec:strategy}
	
	We extend the proximal synthetic control framework of \cite{shi2021theory} to our setting of staggered AI adoption. 
	Since $Y_{jt}(A_{jt})$ is observed, identifying $\tau_{jt}$ reduces to identifying $\E\{Y_{jt}(0)\}$, i.e., the no-AI mean that is unobserved post-adoption. To identify this mean, we initially use outcomes of \textit{not-yet-treated} clinicians as proxies for unmeasured confounders \citep{Miao2018}. 
	When the focal clinician $j$ is treated at $S_j$, a not-yet-treated clinician $k$ with $S_k>t$, referred to as a donor, has observed outcome $Y_{kt}=Y_{kt}(0)$. Because clinicians in the same health system share latent time-varying factors (e.g., system-wide policy changes, staffing cycles), their no-AI outcomes can be informative about the shared latent state $U_t$ even when each individual responds to these factors differently.
	
	We construct two sets of proxies for $U_t$ from other clinicians' observed outcomes $Y_{kt}$: (1) \emph{outcome-confounding proxies}, denoted by a $d_j$-dimensional vector $W_{jt}$, which are causally unaffected by clinician $j$'s AI exposure;
	(2) \emph{treatment-confounding proxies}, denoted by a vector $Z_{jt}$ of dimension $q_j\geq d_j$, which do not causally affect $j$'s untreated outcome.  Both are informative about the shared latent trend $U_t$ \citep{tchetgen2020introduction}. %
	
	Let $W_{jt}(0)$ denote the vector of outcome proxies constructed from donors' no-AI outcomes. Our key identification assumption is that the relationship between $Y_{jt}(0)$ and $W_{jt}(0)$ can be summarized nonparametrically by a so-called \emph{bridge function} $h_j$  such that
	\begin{equation*}
		\E\{Y_{jt}(0)\mid U_t\}
		=\E\{h_j(W_{jt}(0))\mid U_t\}
		\qquad\text{for all }t.
	\end{equation*}
	Under the conditions of Theorem~\ref{thm:npid}, we use $Z_{jt}$ to identify $h_j$ during bridge training. At any monitoring time when $W_{jt}=W_{jt}(0)$, averaging $h_j(W_{jt})$ recovers $\E\{Y_{jt}(0)\}$.
	
	The bridge condition accommodates and extends two familiar models in the literature. 
	The additive model $\E\{Y_{kt}(0)\mid U_t\}=\alpha_k+g(U_t)$ for all $k$ implies parallel trends  in clinicians' mean untreated outcomes as in DiD \citep{CallawaySantAnna2021} and yields the bridge $h_j(w)=w+\alpha_j-\alpha_k$ for a single donor $k$, with the donor weight fixed at one. The linear interactive factor model often used in SC \citep{xu2017generalized} admits a linear bridge as detailed below. Our bridge condition permits both nonparallel trends and nonlinear responses to $U_t$.

	\runhead{Example.}
	Suppose the no-AI outcomes of all clinicians, including the focal clinician and the donors, follow the linear interactive factor model \citep{bai2009panel}
	\begin{equation}\label{eq:factor}
		Y_{kt}(0)=\lambda_k^\top U_t+\varepsilon_{kt},\qquad
		\E(\varepsilon_{kt}\mid U_t)=0,\quad k\in\mathcal N,
	\end{equation}
	where the loading vector $\lambda_k\in\R^r$ describes how clinician $k$ responds to shared latent factors $U_t$, such as changes in workload and staffing. 
	The error $\varepsilon_{kt}$ captures clinician-specific influences on the no-AI outcome, such as an unusually complex mix of patients seen by clinician $k$ in week $t$. 
	We omit intercepts for simplicity.

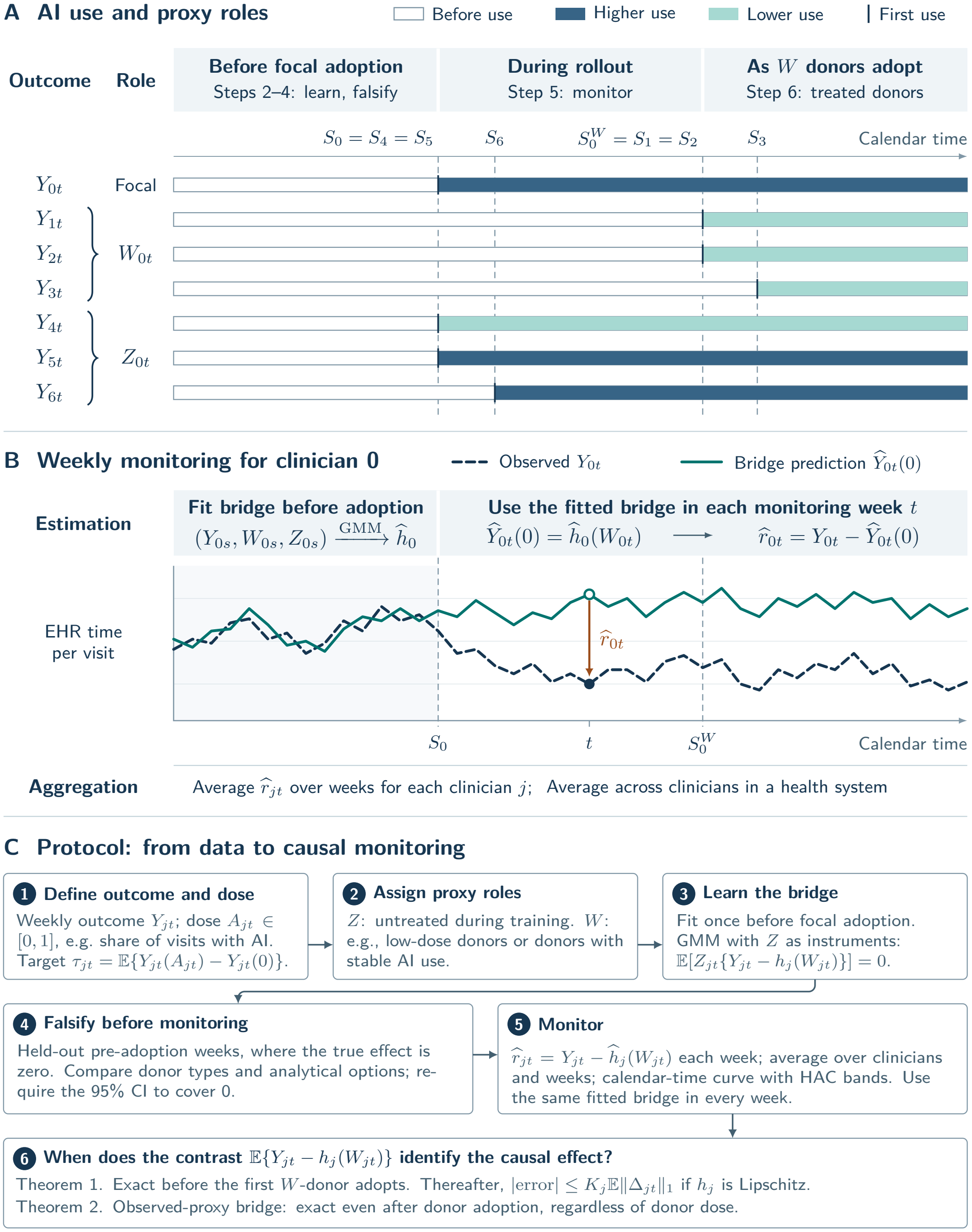
\begin{figure*}[!htp]
		\centering
		\singlespacing
		\resizebox{0.85\linewidth}{!}{%
			\begin{tikzpicture}[x=1pt,y=.97pt,font=\sffamily\fontsize{9}{10.5}\selectfont]
				\definecolor{navy}{HTML}{163651}
				\definecolor{hi}{HTML}{376486}
				\definecolor{lo}{HTML}{A6D9D2}
				\definecolor{sea}{HTML}{00746F}
				\definecolor{rust}{HTML}{9B4D1B}
				\definecolor{slate}{HTML}{435F70}
				\definecolor{contour}{HTML}{8097A6}
				\definecolor{rulecolor}{HTML}{C5D4DB}
				\definecolor{stage}{HTML}{EFF4F7}
				\tikzset{
					every node/.style={inner sep=0pt,outer sep=0pt,text=navy,align=center},
					panel/.style={anchor=west,font=\sffamily\bfseries\fontsize{10.8}{12}\selectfont},
					head/.style={font=\sffamily\bfseries\fontsize{9.4}{10.8}\selectfont},
					tag/.style={font=\sffamily\fontsize{8.7}{10}\selectfont},
					mathlabel/.style={font=\fontsize{10}{11}\selectfont},
					key/.style={anchor=west,font=\sffamily\fontsize{8.6}{10}\selectfont},
					br/.style={decorate,decoration={brace,amplitude=4.6pt},draw=navy,line width=.8pt},
					event/.style={contour,densely dashed,line width=.55pt},
					actual/.style={draw=navy,line width=1.35pt,dash pattern=on 4.1pt off 2.25pt,line join=round,line cap=round},
					pred/.style={draw=sea,line width=1.32pt,solid,line join=round,line cap=round},
					thinrule/.style={draw=rulecolor,line width=.5pt},
					stepbox/.style={draw=contour,fill=white,line width=.5pt,rounded corners=2.2pt},
					stepno/.style={circle,fill=navy,text=white,font=\sffamily\bfseries\fontsize{7.6}{8}\selectfont,minimum size=11pt,inner sep=0pt},
					steptitle/.style={anchor=west,font=\sffamily\bfseries\fontsize{8.6}{10}\selectfont},
					stepbody/.style={anchor=north west,align=left,font=\sffamily\fontsize{8.2}{9.6}\selectfont,text=slate},
					flow/.style={draw=slate,line width=.75pt,-{Latex[length=4.2pt,width=4.2pt]},rounded corners=3pt}
				}
				\newcommand{\strategyref}[2]{\ifcsname r@#1\endcsname\ifcsname hyperref\endcsname\ref*{#1}\else\ref{#1}\fi\else#2\fi}
				\path[use as bounding box] (-61,-384) rectangle (401,226);
				\node[panel] at (-60,218) {\hypertarget{fig:proxies:A}{A}\hspace{8pt}AI use and proxy roles};
				\draw[contour,line width=.55pt] (126,215) rectangle (140,221);
				\node[key] at (144,218) {Before use};
				\fill[hi] (203,215) rectangle (217,221);
				\node[key] at (221,218) {Higher use};
				\fill[lo] (276,215) rectangle (290,221);
				\node[key] at (294,218) {Lower use};
				\draw[navy,line width=.9pt] (352,213.5)--(352,222.5);
				\node[key] at (357,218) {First use};
				\node[head] at (-38,185.5) {Outcome};
				\node[head] at (3,185.5) {Role};
				\fill[stage] (21,170) rectangle (399,201);
				\draw[white,line width=1.6pt] (147,170)--(147,201) (273,170)--(273,201);
				\node[head] at (84,191.5) {Before focal adoption};
				\node[tag] at (84,179) {Steps 2--4: learn, falsify};
				\node[head] at (210,191.5) {During rollout};
				\node[tag] at (210,179) {Step 5: monitor};
				\node[head] at (336,191.5) {As $W$ donors adopt};
				\node[tag] at (336,179) {Step 6: treated donors};
				\draw[contour,-{Latex[length=4pt]}] (21,148)--(399,148);
				\node[tag,anchor=east,text=slate] at (399,157) {Calendar time};
				\foreach \xx in {147,174,273,299}{\draw[event] (\xx,148)--(\xx,21);}
				\node[tag,anchor=east] at (145,157) {$S_0=S_4=S_5$};
				\node[tag] at (174,157) {$S_6$};
				\node[tag,anchor=east] at (271,157) {$S_0^W=S_1=S_2$};
				\node[tag] at (299,157) {$S_3$};
				\foreach \k/\y/\start/\shade in {0/134/147/hi,1/117/273/lo,2/100/273/lo,3/83/299/lo,4/66/147/lo,5/49/147/hi,6/32/174/hi}{
					\node[mathlabel] at (-38,\y) {$Y_{\k t}$};
					\filldraw[fill=white,draw=contour,line width=.5pt] (21,\y-3.35) rectangle (399,\y+3.35);
					\fill[\shade] (\start,\y-3.35) rectangle (399,\y+3.35);
					\draw[navy,line width=.82pt] (\start,\y-4.75)--(\start,\y+4.75);
				}
				\node[tag] at (3,134) {Focal};
				\draw[br] (-20,123)--(-20,77);
				\draw[br] (-20,72)--(-20,26);
				\node[mathlabel] at (3,100) {$W_{0t}$};
				\node[mathlabel] at (3,49) {$Z_{0t}$};
				\draw[thinrule] (-60,13)--(399,13);
				
				\node[panel] at (-60,-2) {\hypertarget{fig:proxies:B}{B}\hspace{8pt}Weekly monitoring for clinician 0};
				\draw[actual] (154,-2)--(170,-2);
				\node[key] at (176,-2) {Observed $Y_{0t}$};
				\draw[pred] (263,-2)--(282,-2);
				\node[key] at (288,-2) {Bridge prediction $\widehat Y_{0t}(0)$};
				\fill[stage] (21,-16) rectangle (399,-48);
				\draw[white,line width=1.6pt] (147,-16)--(147,-48);
				\node[head] at (84,-25) {Fit bridge before adoption};
				\node[head] at (273,-25) {Use the fitted bridge in each monitoring week $t$};
				\node[mathlabel] at (84,-38) {$(Y_{0s},W_{0s},Z_{0s})\xrightarrow{\mathrm{GMM}}\widehat h_0$};
				\node[mathlabel] at (207,-38) {$\widehat Y_{0t}(0)=\widehat h_0(W_{0t})$};
				\draw[slate,-{Latex[length=4pt]},line width=.6pt] (259,-38)--(278,-38);
				\node[mathlabel] at (338,-38) {$\widehat r_{0t}=Y_{0t}-\widehat Y_{0t}(0)$};
				\node[head] at (-22,-32) {Estimation};
				\node[tag] at (-22,-91) {EHR time\\per visit};
				\fill[stage,opacity=.5] (21,-53) rectangle (147,-129);
				\foreach \yy in {-69,-90,-111}{\draw[rulecolor!60,line width=.3pt] (21,\yy)--(399,\yy);}
				\draw[contour,line width=.58pt,-{Latex[length=4pt]}] (21,-53)--(21,-129)--(399,-129);
				\foreach \xx in {147,273}{\draw[event] (\xx,-49)--(\xx,-132);}
				\node[tag] at (147,-140) {$S_0$};
				\node[tag] at (273,-140) {$S_0^W$};
				\node[tag,anchor=east,text=slate] at (399,-140) {Calendar time};
				\draw[actual] plot coordinates {(21,-94) (30,-89) (39,-91) (48,-81) (57,-79) (66,-89) (75,-86) (84,-96) (93,-91) (102,-80) (111,-85) (120,-73) (129,-80) (138,-77) (147,-85) (156,-96) (165,-94) (174,-102) (183,-106) (192,-101) (201,-110) (210,-106) (219,-111) (228,-104) (237,-104) (246,-110) (255,-100) (264,-97) (273,-103) (282,-99) (291,-111) (300,-114) (309,-104) (318,-108) (327,-101) (336,-104) (345,-96) (354,-106) (363,-101) (372,-112) (381,-109) (390,-114) (399,-110)};
				\draw[pred] plot coordinates {(21,-89) (30,-93) (39,-85) (48,-84) (57,-74) (66,-82) (75,-92) (84,-90) (93,-95) (102,-84) (111,-78) (120,-80) (129,-74) (138,-80) (147,-75) (156,-78) (165,-70) (174,-76) (183,-82) (192,-76) (201,-79) (210,-71) (219,-67) (228,-73) (237,-69) (246,-78) (255,-71) (264,-66) (273,-71) (282,-64) (291,-74) (300,-78) (309,-69) (318,-73) (327,-67) (336,-74) (345,-66) (354,-71) (363,-69) (372,-79) (381,-72) (390,-78) (399,-74)};
				\draw[rust,line width=1pt,-{Latex[length=4pt,width=4pt]}] (219,-70)--(219,-107.5);
				\filldraw[fill=white,draw=sea,line width=1.1pt] (219,-67) circle (2.25pt);
				\fill[navy] (219,-111) circle (2.5pt);
				\node[mathlabel,anchor=west,text=rust] at (224,-89) {$\widehat r_{0t}$};
				\draw[contour,line width=.55pt] (219,-129)--(219,-132);
				\node[tag] at (219,-140) {$t$};
				\node[head] at (-22,-162) {Aggregation};
				\draw[thinrule] (21,-151)--(399,-151);
				\node[tag] at (111,-162) {Average $\widehat r_{jt}$ over weeks for each clinician $j$;};
				\node[tag] at (280,-162) {Average across clinicians in a health system};
				\draw[thinrule] (-60,-176)--(399,-176);
				
				\node[panel] at (-60,-192) {\hypertarget{fig:proxies:C}{C}\hspace{8pt}Protocol: from data to causal monitoring};
				\foreach \n/\xa/\ttl/\body in {%
					1/-60/{Define outcome and dose}/{Weekly outcome $Y_{jt}$; dose $A_{jt}\in[0,1]$, e.g.\ share of visits with AI. Target $\tau_{jt}=\mathbb E\{Y_{jt}(A_{jt})-Y_{jt}(0)\}$.},%
					2/97/{Assign proxy roles}/{$Z$: untreated during training. $W$: e.g., low-dose donors or donors with stable AI use.},%
					3/254/{Learn the bridge}/{Fit once before focal adoption. \mbox{GMM} with $Z$ as instruments:\\$\mathbb E[Z_{jt}\{Y_{jt}-h_j(W_{jt})\}]=0$.}%
				}{
					\draw[stepbox] (\xa,-204) rectangle (\xa+145,-256);
					\node[stepno] at (\xa+10,-214) {\n};
					\node[steptitle] at (\xa+19,-214) {\ttl};
					\node[stepbody,text width=132pt] at (\xa+6.5,-224) {\body};
				}
				\draw[flow] (85,-239)--(97,-239);
				\draw[flow] (242,-239)--(254,-239);
				\foreach \n/\xa/\ttl/\body in {%
					4/-60/{Falsify before monitoring}/{Held-out pre-adoption weeks, where the true effect is zero. Compare donor types and analytical options; require the 95\% CI to cover 0.},%
					5/175.5/{Monitor}/{$\widehat r_{jt}=Y_{jt}-\widehat h_j(W_{jt})$ each week; average over clinicians and weeks; calendar-time curve with HAC bands. Use the same fitted bridge in every week.}%
				}{
					\draw[stepbox] (\xa,-268) rectangle (\xa+223.5,-322);
					\node[stepno] at (\xa+10,-278) {\n};
					\node[steptitle] at (\xa+19,-278) {\ttl};
					\node[stepbody,text width=210pt] at (\xa+6.5,-288) {\body};
				}
				\draw[flow] (326.5,-256)--(326.5,-262)--(51.75,-262)--(51.75,-268);
				\draw[flow] (163.5,-293)--(175.5,-293);
				\draw[flow] (287.25,-322)--(287.25,-334);
				\draw[stepbox] (-60,-334) rectangle (399,-378);
				\node[stepno] at (-50,-344) {6};
				\node[steptitle] at (-41,-344) {When does the contrast $\mathbb E\{Y_{jt}-h_j(W_{jt})\}$ identify the causal effect?};
				\node[stepbody,text width=440pt] at (-54,-353) {Theorem~\strategyref{thm:npid}{1}. Exact before the first $W$-donor adopts. Thereafter, $|\mathrm{error}|\le K_j\mathbb E\|\Delta_{jt}\|_1$ if $h_j$ is Lipschitz.\\[1pt]
					Theorem~\strategyref{thm:observed}{2}. Observed-proxy bridge: exact even after donor adoption, regardless of donor dose.};
			\end{tikzpicture}%
			
		}
		\small
		\caption{Identification, estimation, and monitoring protocol illustrated for focal clinician~0. (A) Hypothetical low-dose donors~1--3 supply $W$-proxies, whereas clinicians~4--6 supply $Z$-proxies only during bridge training before clinician~0 adopts AI at $S_0$. (B) We estimate the bridge by the generalized method of moments (GMM) using $Z$ as instruments. The vertical arrow shows the observed outcome minus its predicted no-AI value in week $t$. (C) We fit the bridge once per proxy selection and apply it throughout monitoring. Step~6 summarizes when monitoring is exact and when it is approximate under Theorems~\ref{thm:npid} and~\ref{thm:observed}.}\label{fig:proxies}
	\end{figure*}

	For illustration, consider focal clinician~$0$ in \hyperlink{fig:proxies:A}{Figure~\ref{fig:proxies}A}, for whom $W_{0t}(0)=(Y_{1t}(0),Y_{2t}(0),Y_{3t}(0))^\top$. Suppose there exist weights $\beta_0=(\beta_{01},\beta_{02},\beta_{03})^\top$ such that $\lambda_0=\sum_{\ell=1}^3\beta_{0\ell}\lambda_\ell$. The weighted combination of the three donor clinicians' no-AI outcomes then responds, on average, to changes in $U_t$ in the same way as clinician~0's outcome would in the absence of AI. This gives a linear bridge function $h_0(w)=\beta_0^\top w$ satisfying
	\[
	\E\{Y_{0t}(0)\mid U_t\}
	=\E\{h_0(W_{0t}(0))\mid U_t\}
	=\lambda_0^\top U_t.
	\]
	For instance, suppose each of the three donors receives a weight of $1/3$. In the absence of ambient AI scribes, a staffing shortage that adds 1, 2, and 3 minutes to expected EHR time per visit for clinicians~1--3, respectively, would add 2 minutes for clinician~0. 
	
	More generally, write $W_{jt}(0)=\Lambda_W U_t+\varepsilon_{Wt}$, where $\Lambda_W\in\R^{d_j\times r}$.  A linear bridge exists whenever
	\begin{equation}\label{eq:loadingmatch}
		\lambda_j=\Lambda_W^\top\beta_j.
	\end{equation}
	If $\Lambda_W$ has full column rank (requiring $d_j\geq r$), this equation can be solved for any	$\lambda_j$. When $d_j>r$, the solution is not unique, but all solutions yield the same counterfactual mean $\E\{Y_{jt}(0)\} =\lambda_j^\top\E(U_t)=\beta_j^\top\E\{W_{jt}(0)\}$ (see Section~B of the Supplement). Consequently
	\begin{equation*}
		\tau_{jt}=\E\{Y_{jt}-h_j(W_{jt}(0))\}\text{ where } h_j(w)=\beta_j^\top w.
	\end{equation*}

	To see the role of clinicians~$4$--$6$ as $Z$-proxies, note that the loadings are unobserved, so we must learn the weights from noisy outcomes. During bridge training, all seven clinicians are untreated. Let $\varepsilon_{Wt}$ and $\varepsilon_{Zt}$ collect the errors of the two donor groups and suppose $\varepsilon_{Zt}\ind \varepsilon_{Wt}\ind \varepsilon_{jt}\mid U_t$. Importantly, this condition allows arbitrary dependence among clinicians within each proxy group, for example, due to shared patients or departmental workflows. 
	For any weights satisfying \eqref{eq:loadingmatch}, the residual $e_{jt}=Y_{jt}-\beta_j^\top W_{jt} =\varepsilon_{jt}-\beta_j^\top\varepsilon_{Wt}$ shares the errors $\varepsilon_{Wt}$ with $W_{jt}$. Consequently, the least-squares moment
	\[
	\E[W_{jt}(0)\{Y_{jt}(0)-\beta_j^\top W_{jt}(0)\}]
	=-\E(\varepsilon_{Wt}\varepsilon_{Wt}^\top)\beta_j\neq 0,
	\]
	so least squares need not recover a valid bridge. This is the well-known errors-in-variables problem in linear regression \citep{carroll2006measurement}. In contrast, the $Z$-proxies track the shared factors while remaining orthogonal to the residual:
	\[
	\E[Z_{jt}(0)\{Y_{jt}(0)-\beta_j^\top W_{jt}(0)\}]
	=-\E(\varepsilon_{Zt}\varepsilon_{Wt}^\top)\beta_j
	=0.
	\]
	This $Z$-moment uniquely identifies the weights if the average of $\E(Z_{jt}W_{jt}^\top)$ during bridge training has full column rank (requiring $d_j\leq\min(q_j,r)$). %

	\subsection{Construction and selection of confounding proxies}
	Importantly, the treatment-confounding proxies, $Z_{jt}$, are used 
	only during a pre-adoption period to identify the bridge function 
	(Figure~\ref{fig:proxies}A). We refer to this as 
	\emph{asymmetric proxy availability}: $Z_{jt}$ are needed only 
	while the bridge is learned, whereas $W_{jt}$ are needed at every 
	monitoring time. This asymmetry allows monitoring to continue 
	after the $Z$-donors adopt AI. The $Z$-proxies may even include 
	outcomes of clinicians who adopted AI before $S_j$, provided that 
	they remained untreated for a sufficiently long period to identify 
	the bridge function. In contrast, because $W$-donors may eventually 
	adopt AI, we select clinicians who rarely use AI, preferably those 
	who remain untreated for as long as possible. 
	We call a donor low-dose at time $t$ if its dose does not exceed 
	a prespecified threshold $\delta\in(0,1]$.
	Including more donors in $Z_{jt}$ and $W_{jt}$ may make these 
	proxies more informative about $U_t$.
	
	Operationally, define the \emph{first donor adoption time} $S^W_j = \min_{k \in \myWset_j} S_k$,  where $\myWset_j$ denotes the set of donors supplying $W_{jt}$. For $t<S_j^W$, all $W$ donors have dose zero, so $W_{jt}=W_{jt}(0)$ by consistency. At $S_j^W$, at least one donor's outcome may be affected by their own AI use. We distinguish three windows:  a pre-adoption training period $\mathcal{T}^{\pre}_j \mathrel{\subseteq} \{t: t < S_j\}$, a during-rollout monitoring period $	\mathcal{T}^0_j = \{t: S_j \le t < S^W_j\}$, and a post-rollout monitoring period $\mathcal{T}^1_j = \{t: t \ge \max(S_j,S_j^W)\}$, during which $W_{jt}$ may be contaminated by donors' own AI use.
	It is possible that some low-dose donors adopted before $S_j$, in which case $\mathcal T_j^0$ may be empty and donors may use AI even during bridge training (see Section~\ref{sec:npid}).
	
	To clarify the potential outcome notation, the zero in 	$Y_{jt}(0)$ refers to the focal clinician's dose, whereas the zero in $W_{jt}(0)$ refers to the doses of the clinicians whose outcomes constitute the proxies (hereafter referred to as donors). For a single donor $k$, $W_{jt}=Y_{kt}$ and $W_{jt}(0)=Y_{kt}(0)$. In each potential outcome $Y_{kt}(0)$, only donor $k$'s dose is set to zero, while all other clinicians' doses, including $j$'s, remain at their observed values. We define $Z_{jt}(0)$ analogously. 
	
	In a large healthcare system, it may be preferable to aggregate outcomes from several clinicians  as a proxy. Such aggregation may reduce measurement error by averaging out idiosyncratic errors $\varepsilon_{kt}$ in \eqref{eq:factor} while preserving the shared 
	latent signal $U_t$. For example, in our application, the focal unit is an individual clinician, while each coordinate of $W_{jt}$ or $Z_{jt}$ is constructed by averaging outcomes across eligible clinicians in another department.  
	The identification assumptions  are imposed on the resulting aggregate proxies.
	
	\section{Identification and approximation}\label{sec:npid}
	In this section, we consider a nonparametric bridge function $h_j(w)$ and study when the contrast
	\begin{equation*}
		\tau_{jt}^{\mathrm{ld}}=\E\{Y_{jt}-h_j(W_{jt})\}
	\end{equation*}
	using observed proxies $W_{jt}$	identifies $\tau_{jt}$ and how large the approximation error can be when the donors themselves used AI and $W_{jt}\neq W_{jt}(0)$. We first consider a bridge function for the untreated proxies $W_{jt}(0)$, then consider an alternative bridge function for the observed proxies in Section~\ref{sec:observed}.
	
	\begin{assumption}[Consistency and no treatment history]\label{ass:np1}
		For any $j\in\mathcal N$, $Y_{jt}=Y_{jt}(A_{jt})$, where $A_{jt}=0$ when $t<S_j$. Potential outcomes at $t$ do not depend on past dose history.
	\end{assumption}
	\begin{assumption}[No interference with the outcome proxies]\label{ass:np2}
		For a fixed proxy construction, changing only the focal clinician's dose $A_{jt}$ leaves both $W_{jt}$ and $W_{jt}(0)$ unchanged.
	\end{assumption}
	\begin{remark}
		Write $W_{jt}^{[a]}$ for the same proxy when only the focal dose is set to $a$ and donor doses remain as observed. Assumption~\ref{ass:np2} gives $W_{jt}^{[a]}=W_{jt}$ for all $a\in[0,1]$. The donors' own AI use can still make $W_{jt}$ differ from $W_{jt}(0)$. Other clinicians' AI use may affect the focal outcome, subject to the stated proxy and bridge assumptions.
	\end{remark}
	Assumption~\ref{ass:np1} rules out effect carryover from earlier use. Assumption~\ref{ass:np2} is plausible when clinicians across different departments operate independently and see different patients with minimal shared decision-making, so that the focal clinician's interaction with AI does not directly alter the donor clinicians' outcome from other departments.
	
	\begin{assumption}[Pre-adoption proxy conditional independence]\label{ass:np3}
		For all $t\in\mathcal T_j^{\pre}$, $Y_{jt}=Y_{jt}(0)$, $W_{jt}=W_{jt}(0)$, $Z_{jt}=Z_{jt}(0)$, and $Z_{jt}\ind (Y_{jt}(0),W_{jt}(0))\mid U_t$.
	\end{assumption}
	Assumption~\ref{ass:np3} states that the $Z$-proxies only co-vary with $(Y_{jt}(0),W_{jt}(0))$ through the shared latent state $U_t$. This assumption is stated only for $\mathcal T_j^{\pre}$, because $Z_{jt}$ is used exclusively in the pre-adoption period to identify the bridge function. In the linear factor model of Section~\ref{sec:strategy}, this restriction follows from $\varepsilon_{Zt}\ind(\varepsilon_{jt},\varepsilon_{Wt})\mid U_t$.
	\begin{assumption}[Bridge for untreated proxies]\label{ass:np4}
		There exists a function $h_j:\R^{d_j}\to\R$ with $\E\{h_j(W_{jt}(0))^2\}<\infty$ for all $t$, such that for all $t$, $\E\{Y_{jt}(0)\mid U_t\}=\E\{h_j(W_{jt}(0))\mid U_t\}$.
	\end{assumption}
	The function $h_j$ is the \emph{outcome confounding bridge function}: it characterizes the relationship between proxies $W_{jt}(0)$ and $Y_{jt}(0)$ through the latent state $U_t$. Assumption~\ref{ass:np4} does not restrict $h_j$ to be linear or even parametric, and one can further adjust for baseline clinician characteristics in the function. Preserving the nonparametric form of $h_j$ is precisely what allows identification without the parallel trends assumption required by	difference-in-differences \citep{CallawaySantAnna2021} or the linear interactive factor model commonly used in	synthetic control methods \citep{xu2017generalized}. Importantly, Assumption~\ref{ass:np4} requires the same bridge function to hold throughout the training and monitoring periods.
	\begin{assumption}[Completeness and support]\label{ass:np5}
		\emph{(1) Completeness.} Let $L\in\mathcal T_j^{\pre}$ denote a randomly selected training time, drawn independently of the data from a distribution assigning positive mass to every $t\in\mathcal T_j^{\pre}$. Under the pooled training law $p(W_{jL},Z_{jL})=\sum_{t\in\mathcal T_j^{\pre}}\Pr(L=t)p(W_{jt},Z_{jt})$, for any square-integrable function $g$, $\E\{g(W_{jL})\mid Z_{jL}\}=0$ a.s.\ implies $g(W_{jL})=0$ a.s. \emph{(2) Support.} At each target monitoring time $t$, the laws of both $W_{jt}(0)$ and $W_{jt}$ are absolutely continuous with respect to the marginal training law of $W_{jL}$.
	\end{assumption}
	
	The first part of Assumption~\ref{ass:np5} is formally known as a completeness condition, which characterizes the informativeness of $Z$ about $W$ during bridge training and ensures uniqueness of the bridge \citep{newey2003instrumental,Miao2018,shi2021theory}. We only require it for the pooled training law, rather than separately at each $t$, because we pool observations across training times to identify a single bridge function $h_j$, with only one realization observed at each time.
	The support condition ensures that a bridge which is uniquely determined on the training support is also uniquely determined almost surely under the laws of both $W_{jt}(0)$ and $W_{jt}$ during monitoring.
	Assumption~\ref{ass:np5} facilitates identification by ensuring uniqueness of the bridge function on the relevant support. However, identification of the causal effect does not generally require a unique bridge \citep{shi2021theory}, as illustrated in Section~B of the Supplement.

	When $A_{kt}>0$ for all $k\in\mathcal N$ at time $t$ and no external untreated outcomes are observed, $\tau_{jt}$ is not point identified in general under Assumptions~\ref{ass:np1}--\ref{ass:np5} alone (see Section~D of the Supplement). This motivates two routes for monitoring after donor adoption: Theorem~\ref{thm:npid}(iii) below bounds the error of using low-dose donors as approximately untreated controls, whereas Theorem~\ref{thm:observed} gives alternative conditions under which $\tau_{jt}^{\mathrm{ld}}=\tau_{jt}$ at any donor dose.

	\begin{theorem}[Monitoring with low-dose donors under asymmetric proxy availability]\label{thm:npid}
		Fix $j\in\mathcal N$ and the low-dose donor set $\myWset_j$. Suppose Assumptions~\ref{ass:np1}--\ref{ass:np5} hold.
		
		\noindent\emph{(i) Pre-adoption training.} For $t\in\mathcal T_j^{\pre}$, $h_j$ is the unique square-integrable solution to $\E\{Y_{jt}-h_j(W_{jt})\mid Z_{jt}\}=0$ on the training support.
		
		\noindent\emph{(ii) During rollout.} For $t\in\mathcal T_j^0$, $W_{jt}=W_{jt}(0)$ almost surely, so $\E\{Y_{jt}(0)\}=\E\{h_j(W_{jt})\}$,  and $\tau_{jt}^{\mathrm{ld}}=\tau_{jt}$.
		
		\noindent\emph{(iii) Post-rollout.} For $t\in\mathcal T_j^1$, suppose $\E|h_j(W_{jt})|<\infty$. Then $\tau_{jt}^{\mathrm{ld}}$ is identified and $\tau_{jt}^{\mathrm{ld}}-\tau_{jt}=-\E\{h_j(W_{jt})-h_j(W_{jt}(0))\}$. 
		Define the proxy contamination vector $\Delta_{jt}=W_{jt}-W_{jt}(0)$.
		If $h_j$ is $K_j$-Lipschitz with respect to the $\ell_1$ norm on a domain containing both $W_{jt}(0)$ and $W_{jt}$, then
		\begin{equation}\label{eq:bound}
			|\tau_{jt}^{\mathrm{ld}}-\tau_{jt}|\le K_j\E\|\Delta_{jt}\|_1.
		\end{equation}
		If the proxy contamination at dose threshold $\delta$ also satisfies $\|\Delta_{jt}\|_\infty\le C\delta$ almost surely for some constant $C\geq 0$, then $|\tau_{jt}^{\mathrm{ld}}-\tau_{jt}|\le K_j d_j C\delta$. 
		For a linear bridge $h_j(w)=b_j+\beta_j^\top w$, we have $\tau_{jt}^{\mathrm{ld}}-\tau_{jt}=-\beta_j^\top\E(\Delta_{jt})$. Under the same contamination restriction, a sharper bound is $|\tau_{jt}^{\mathrm{ld}}-\tau_{jt}|\le C\delta\|\beta_j\|_1$.
	\end{theorem}
	Parts~(i) and~(ii) of Theorem~\ref{thm:npid} follow from \cite{shi2021theory}, whereas part~(iii) characterizes the error arising from proxy contamination after donor adoption. 
	The bound in \eqref{eq:bound} highlights two sources of approximation error: the magnitude of proxy contamination, $\E\|\Delta_{jt}\|_1$, and the sensitivity of the bridge to changes in the proxies, as quantified by $K_j$. %
	A second-order Taylor expansion for smooth nonlinear bridges and implications for averaged outcome proxies are provided in Section~E of the Supplement. For late-adopting clinicians, some low-dose donors may already have started using AI during the focal clinician's pre-adoption training period. Section~F of the Supplement bounds the additional error from training with contaminated proxies. Section~G discusses donor selection.
	The proofs of parts~(i)--(ii) and~(iii) are given in Sections~A and~E of the Supplement, respectively.
	We further establish novel identification results for the dose-specific ATT in Section~C of the Supplement.

	\subsection{Exact identification after donor adoption}\label{sec:observed}
	
	We now show that the same contrast $\tau_{jt}^{\mathrm{ld}}$ can exactly identify $\tau_{jt}$ even after donors adopt AI when the bridge function is defined for the observed proxies $W_{jt}$.
	
	\smallskip\noindent\textbf{Assumption $4'$} (Bridge for observed proxies). There exists a function $h_j:\R^{d_j}\to\R$ with $\E\{h_j(W_{jt})^2\}<\infty$ for all $t$, such that for all $t$, $\E\{Y_{jt}(0)\mid U_t\}=\E\{h_j(W_{jt})\mid U_t\}$.
	
	We retain Assumptions~\ref{ass:np1} and~\ref{ass:np2} and modify Assumptions~\ref{ass:np3} and~\ref{ass:np5} accordingly. In Assumption~\ref{ass:np3}, we drop the requirement that $W_{jt}=W_{jt}(0)$, allowing $W$-donors to use AI during training, and replace $W_{jt}(0)$ with $W_{jt}$ in the conditional independence condition. In Assumption~\ref{ass:np5}, we retain the pooled completeness condition and impose the support condition only on $W_{jt}$. We denote these modified assumptions by Assumptions~$3'$ and~$5'$, respectively.
	
	\begin{theorem}[Exact identification with observed proxies]\label{thm:observed}
		Under Assumptions~\ref{ass:np1}, \ref{ass:np2}, $3'$, $4'$, and $5'$, the training moments in Theorem~\ref{thm:npid}(i) identify $h_j$ on the training support. For every $t\in\mathcal T_j^0\cup\mathcal T_j^1$,
		\begin{equation*}
			\E\{Y_{jt}(0)\}=\E\{h_j(W_{jt})\},\qquad \tau_{jt}^{\mathrm{ld}}=\tau_{jt}.
		\end{equation*}
	\end{theorem}

	Theorem~\ref{thm:observed} requires no upper bound on donor dose and is proved in Section~D of the Supplement. Although Assumptions~\ref{ass:np4} and~$4'$ are generally non-nested, the former may be more plausible in our setting, as clinicians' untreated outcomes are driven by a shared healthcare system environment, while their observed outcomes may additionally reflect heterogeneous patterns of AI use.
	
	Both theorems use the same form of training moments and monitoring contrast, although the underlying bridge functions need not be the same. Given Assumption~\ref{ass:np4} and provided that $h_j(W_{jt})$ is square-integrable for all $t$, the same $h_j$ satisfies Assumption~$4'$ if and only if, for every $t$,
	\begin{equation*}
		\E\{h_j(W_{jt})-h_j(W_{jt}(0))\mid U_t\}=0.
	\end{equation*}
	For a linear bridge, this requires the effects of AI on donor outcomes to cancel in conditional expectation under the bridge weights, which can be restrictive under staggered adoption.
	
	However, Assumption~$4'$ allows a different bridge to be learned directly from treated donors. As an oversimplified example, if $W_{jt}=W_{jt}(0)+\gamma_j$ throughout training and monitoring for a time-invariant vector $\gamma_j$, an untreated bridge $h_j^0(w)$ induces an observed bridge $h_j^{\mathrm{obs}}(w)=h_j^0(w-\gamma_j)$. For a linear bridge, the persistent effects of AI on donor outcomes are absorbed into the intercept.
	This observation suggests a complementary strategy for donor selection. Whereas Theorem~\ref{thm:npid} favors donors who remain untreated for as long as possible and subsequently use AI infrequently, Theorem~\ref{thm:observed} motivates considering donors who adopted AI sufficiently early for their patterns of use and associated workflow changes to have stabilized before the focal clinician's training period. Such donors may help preserve a stable bridge relationship throughout training and monitoring, even at high doses. 
	
	\section{Estimation and inference}\label{sec:estimation}
	
	Even when $\E\{Y_{jt}(0)\}$ is identified for each $(j,t)$, only a single realization of $(Y_{jt},W_{jt})$ is available at each $(j,t)$, so estimation requires pooling information over time, across clinicians, or both. We focus on the regime relevant to longitudinal monitoring of a single health system, in which $T$ grows while $N$ is held fixed.
	
	\subsection{Estimation}\label{sec:gmm}
	
	\runhead{Stage 1: Bridge estimation in the pre-adoption period.} Following \cite{shi2021theory}, we posit a parametric or sieve bridge $h_j(\cdot;\theta_j)$ for each focal clinician $j$ and estimate $\theta_j$ by applying the generalized method of moments (GMM) to the pre-adoption time series (Figure~\ref{fig:proxies}B). With user-specified instrument functions $\phi_j(Z_{jt})$, the conditional moment restrictions in Theorem~\ref{thm:npid}(i) imply
	\begin{equation*}
		\E\left[\phi_j(Z_{jt})\{Y_{jt}-h_j(W_{jt};\theta_j)\}\right]=0,\quad t\in\mathcal T_j^{\pre}.
	\end{equation*}
	We pool these moments across pre-adoption training times to estimate a single bridge function for each focal clinician. The same estimation procedure applies to both Theorems~\ref{thm:npid} and \ref{thm:observed}.
	
	\runhead{Stage 2: Monitoring and aggregation in the post-adoption period.} For monitoring both during and after rollout, we use the same $\hat\theta_j$ from Stage~1 and define the predicted counterfactual outcome $\widehat Y_{jt}(0)=h_j(W_{jt};\hat\theta_j)$ and the \emph{bridge-adjusted outcome difference} $\hat r_{jt}=Y_{jt}-\widehat Y_{jt}(0)$ (Figure~\ref{fig:proxies}B). To estimate the aggregated contrast over a given time window, we replace $\tau_{jt}$ in \eqref{eq:window-pop} with $\hat r_{jt}$. The resulting estimator targets the corresponding weighted average of $\tau_{jt}^{\mathrm{ld}}$. Its approximation error relative to the target causal effect is the same weighted average of the clinician-week errors $\tau_{jt}^{\mathrm{ld}}-\tau_{jt}$, which is zero under the exact identification conditions in Theorems~\ref{thm:npid}(ii) and~\ref{thm:observed}.
	
	To describe how the contrast varies over calendar time, we project the weekly calendar-time contrasts (Section~M.4 of the Supplement) onto a prespecified spline basis to obtain the smooth curve $g(t;\beta)=\beta^\top b(t)$. Even when the smooth mean model is misspecified, the resulting curve estimates a finite-dimensional projection of the underlying contrast curve, which has a causal interpretation under the exact identification conditions.
	
	To reduce sensitivity to the choice of proxies, one can estimate separate bridges using multiple proxy selections and average the resulting counterfactual predictions (Section~H.1 of the Supplement).
	
	\subsection{Inference for temporally aggregated effects}\label{sec:inference}
	
	We conduct inference by stacking the estimating equations for all bridges with those for the aggregated contrasts, thereby accounting for uncertainty in bridge estimation. This extends the inference framework of \cite{shi2021theory} from a single treated unit to multiple treated units with staggered adoption, potentially shared donors, and unit-specific training and monitoring periods. Asymptotic normality follows from standard estimating equation arguments under suitable regularity conditions. Details are provided in Section~H.2 of the Supplement.
	
	For the aggregated contrast over a given time window in \eqref{eq:window-pop}, we construct clinician-specific contributions at each calendar time $t$ that account for both the variability in $\hat r_{jt}$ (Stage~2) and the uncertainty in estimating $\theta_j$ (Stage~1). Shared donors may induce correlation across focal clinicians in both stages. 
	We therefore sum the clinician-specific contributions at each calendar time before applying the Newey--West heteroskedasticity and autocorrelation consistent (HAC) covariance estimator \citep{NeweyWest1987,andrews1991heteroskedasticity}. This approach accommodates serial dependence over time without requiring independence across clinicians.
	
	The same approach applies to the time-smoothed contrast curve $g(t;\beta)$. We obtain pointwise confidence intervals (CIs) using the HAC covariance estimator for $\hat\beta$ and the delta method. These CIs quantify sampling uncertainty in a finite-dimensional projection of the mean contrast curve. Conformal prediction intervals following \cite{Chernozhukov2021} are discussed in Section~I of the Supplement.
	
	\section{Monitoring ambient AI scribes}\label{sec:application}
	\subsection{Data}\label{sec:data}
	We study the introduction of ambient AI scribes at Michigan Medicine, where the first recorded AI use among monitored clinicians occurred in January 2025, followed by rollout across specialties. We use data from Epic, the health system's EHR platform. Each record summarized one clinician's activity for one week, including the number of encounters, the number of ambient scribe sessions, visit-linked EHR time, and total EHR time. The original data extract contained 665,379 clinician-week records for 4,653 clinicians over 143 weeks, from January 1, 2024 to September 21, 2026. 
	We restricted eligibility to 1,793 clinicians classified as ``Physician'' in Epic who had positive recorded EHR time before April 1, 2024, hereafter referred to as eligible clinicians. A qualifying AI adopter is an eligible clinician who first used the ambient AI scribe in 2025 or later and had at least eight subsequent weeks of follow-up. The final monitoring cohort comprises the 752 qualifying AI adopters in the 28 specialties with at least 20 eligible clinicians that also had at least eight qualifying adopters (1,362 eligible clinicians; Supplementary Figure~S1).

	We define the week of first AI use as the first week with at least one ambient session. For clinician $j$ in week $t$, we measure the AI dose $A_{jt}$ as the number of ambient sessions divided by the number of encounters, capped at one and defined only for weeks with at least one encounter. This measure approximates the proportion of visits using AI. Our primary outcome $Y_{jt}$ is weekly mean EHR time per visit, calculated by dividing the total recorded EHR minutes associated with eligible encounters by the number of such encounters.
	Secondary outcomes are visits per week and total weekly EHR time, which includes work outside visits. These measures are derived from EHR audit logs, whose definitions are vendor-specific and sensitive to how activity is attributed \citep{sinsky2020metrics}. Examining these outcomes jointly is important: a reduction in time per visit may not reduce overall EHR time if clinicians see more patients or reallocate the time saved to other EHR activities, such as reviewing test results and responding to messages. 
	We exclude inactive weeks with zero recorded EHR time, which may reflect vacations or other leaves of absence. We retain active weeks with no patient encounters for the two secondary outcomes, while EHR time per visit is undefined.
	
	\subsection{Construction of synthetic controls}\label{sec:design}
	The analysis follows the protocol in \hyperlink{fig:proxies:C}{Figure~\ref{fig:proxies}C}. 
	For each focal clinician, we construct a separate synthetic control for that clinician's weekly outcome. We aggregate the proxies at the department level to reduce idiosyncratic noise while retaining information about shared hospital-level latent time trends. 
	We identified 275 eligible low-dose donors in 26 departments (Section~G of the Supplement). For a low-dose donor, the ratio of total ambient sessions to total encounters in the eight calendar weeks beginning with first use is at most 10\%; we omit these eight weeks when constructing $W$. In each of 40 random selections, we exclude the focal clinician's department and draw three eligible departments for $W$ and six other eligible departments for $Z$. For $W$, we use low-dose donors' outcomes. For $Z$, we use outcomes of clinicians with no recorded AI use through the end of the training period. Within each proxy department and week, we calculate aggregated EHR time per visit by dividing total visit-linked minutes by total visits among eligible active donors with visits. For weekly visits and total weekly EHR time, we average across eligible active donors, including those with no visits that week. Section~M.8 of the Supplement presents a multi-resolution analysis that further aggregates the focal outcome at the department level.
	
	We fit a separate linear bridge with an intercept by identity-weight GMM for each focal clinician and random donor department selection, using equal weights over training weeks. Specifically, for each focal clinician $j$, we specify $h_j(W_{jt};\theta_j)=\alpha_j+\beta_j^\top W_{jt}$, where $W_{jt}$ consists of the three department-level outcome proxies, and use $\phi_j(Z_{jt})=(1,Z_{jt}^\top)^\top$ as the treatment proxy vector. For monitoring, we exclude the eight weeks immediately preceding $S_j$ (washout period) to allow for onboarding and initial workflow adjustment around first AI use, and fit the bridge using all available weeks before the washout, $t<S_j-8$ (45 to 126 calendar weeks). Each fit requires at least 20 complete training weeks and a full-column-rank empirical cross-moment matrix (see Section~M.9 of the Supplement). For each clinician-week, we average the available counterfactual predictions from the 40 random proxy selections. Details of proxy construction and estimation are provided in Section~K of the Supplement.
	
	For the main analysis, we estimate the time-window average in \eqref{eq:window-pop} over the final 26 weeks (from March 30 to September 21, 2026). For each outcome, we include clinicians with an observed 2024 reference and at least six post-adoption weeks in this window with both an observed outcome and a proximal prediction. We average the bridge-adjusted differences over those weeks within each clinician, then average the clinician-specific means with equal weight across the included clinicians. We also average the clinician-specific contrasts within each of the 28 departments for all three outcomes (see Section~M.2 of the Supplement). We sum the influence contributions across clinicians within each calendar week and use a  HAC variance estimator with an eight-week bandwidth, denoted HAC(8), to account for shared weekly shocks, serial correlation, and uncertainty in bridge estimation.

	\subsection{Falsification tests in held-out pre-adoption data}\label{sec:validation}
	
	The true effect of AI use before adoption is zero, providing an opportunity to falsify alternative donor selection and estimation strategies. Using a common pre-adoption window held out from training, we compare (1) never-adopters with low-dose adopters as donors and (2) the proposed proximal approach with three conventional methods. We consider a falsification test to fail if the 95\% confidence interval (CI) excludes zero.
	
	We fit a separate bridge for each clinician and outcome using all available weeks from January 1 to September 9, 2024 (37 weeks), and evaluate predictions from September 16 to November 4, 2024 (eight weeks). Consistent with our monitoring design, we exclude the eight weeks immediately preceding the first recorded AI use (November 11 to December 30, 2024) from both training and evaluation.

\begin{figure}[!htbp]\singlespacing
		\centering
		\begingroup\sffamily\footnotesize
		\definecolor{fpblue}{HTML}{3565D6}\definecolor{fpred}{HTML}{B3261E}%
		\newdimen\fplab\settowidth{\fplab}{Low-dose adopters}%
		\newdimen\fpw\fpw=\dimexpr(\columnwidth-\fplab-7pt-0.18in-8pt)/3\relax%
		\newdimen\fprow\fprow=\dimexpr 0.64in/41*10\relax%
		\newdimen\fpup\fpup=\dimexpr 4.1\fprow+25pt\relax%
		\newdimen\fpleft\fpleft=\dimexpr-\fplab-5pt\relax%
		\tikzset{fpspine/.style={black!55,line width=.5pt},fpgrid/.style={black!12,line width=.4pt},fpsep/.style={black!15,line width=.4pt}}
		\def\fpok#1#2#3#4{\draw[fpblue,line width=.9pt] (#3,#1) -- (#4,#1);\fill[fpblue] (#2,#1) circle[radius=1.25pt];}%
		\def\fpbad#1#2#3#4{\draw[fpred,line width=.9pt] (#3,#1) -- (#4,#1);\fill[fpred] (#2,#1) circle[radius=1.25pt];}%
		\def\fppanel#1#2#3#4#5#6#7#8{%
			\pgfmathsetlengthmacro{\fpsx}{\fpw/(#4-#3)}%
			\pgfmathsetmacro{\fptop}{#6+0.55}%
			\begin{scope}[shift={({#1*(\fpw+0.09in)},#7)},x=\fpsx,y=\fprow,xshift={-(#3)*\fpsx},yshift={-0.45*\fprow}]
				\foreach \t in {#5} {\draw[fpgrid] (\t,0.45) -- (\t,\fptop);}
				\foreach \s in {2,...,#6} {\draw[fpsep] (#3,\s-0.5) -- (#4,\s-0.5);}
				\draw[black!70,line width=.6pt] (0,0.45) -- (0,\fptop);
				\draw[fpspine] (#3,\fptop) -- (#3,0.45) -- (#4,0.45);
				\foreach \t in {#5} {\pgfmathtruncatemacro{\ta}{abs(\t)}\draw[fpspine] (\t,0.45) -- ++(0,-2pt) node[below,inner sep=1.5pt] {\ifdim\t pt<0pt $-$\fi\ta};}%
				\ifx\relax#2\relax\else\node[anchor=south,inner sep=0pt,yshift=2.5pt] at ({(#3+#4)/2},\fptop) {#2};\fi%
				#8
		\end{scope}}%
		\begin{tikzpicture}
			\fppanel{0}{EHR min/visit}{-3.2}{6.0}{-2,0,2,4}{2}{\fpup}{%
				\node[anchor=south west,font=\bfseries,inner sep=0pt,yshift=2.5pt] at ([xshift=\fpleft]-3.2,2.55) {A};
				\foreach \lab/\r in {Never-adopters/2, Low-dose adopters/1} {\node[anchor=east,inner sep=0pt,xshift=-5pt] at (-3.2,\r) {\lab};}
				\fpok{2}{0.09}{-2.61}{2.78}
				\fpok{1}{-0.11}{-2.69}{2.48}}
			\fppanel{1}{Visits/week}{-3.9}{16.6}{0,5,10,15}{2}{\fpup}{%
				\fpbad{2}{3.98}{0.92}{7.04}
				\fpok{1}{0.44}{-2.71}{3.60}}
			\fppanel{2}{Total EHR min/week}{-5.0}{16.6}{0,5,10,15}{2}{\fpup}{%
				\fpbad{2}{6.80}{2.43}{11.17}
				\fpok{1}{2.57}{-3.83}{8.97}}
			\fppanel{0}{}{-3.2}{6.0}{-2,0,2,4}{4}{0pt}{%
				\node[anchor=south west,font=\bfseries,inner sep=0pt,yshift=2.5pt] at ([xshift=\fpleft]-3.2,4.55) {B};
				\foreach \lab/\r in {Before--after/4, DiD/3, Least squares/2, Proximal/1} {\node[anchor=east,inner sep=0pt,xshift=-5pt] at (-3.2,\r) {\lab};}
				\fpok{4}{-0.08}{-1.56}{1.39}
				\fpbad{3}{2.44}{1.20}{3.67}
				\fpok{2}{-0.03}{-1.38}{1.32}
				\fpok{1}{-0.11}{-2.69}{2.48}}
			\fppanel{1}{}{-3.9}{16.6}{0,5,10,15}{4}{0pt}{%
				\node[anchor=north,inner sep=0pt,yshift=-10.5pt] at (6.35,0.45) {\% of the 2024 level};
				\fpbad{4}{7.83}{4.20}{11.46}
				\fpbad{3}{8.22}{5.95}{10.50}
				\fpbad{2}{3.41}{1.68}{5.14}
				\fpok{1}{0.44}{-2.71}{3.60}}
			\fppanel{2}{}{-5.0}{16.6}{0,5,10,15}{4}{0pt}{%
				\fpbad{4}{5.30}{1.98}{8.63}
				\fpbad{3}{9.65}{7.57}{11.73}
				\fpbad{2}{3.79}{2.09}{5.49}
				\fpok{1}{2.57}{-3.83}{8.97}}
		\end{tikzpicture}
		\endgroup
		\caption{Falsification tests in the common held-out pre-adoption window. (A) Comparison of low-dose donors and never-adopters using the proposed method. (B) Comparison of the proposed method (using low-dose donors) with three competing methods. Points represent estimated effects as percentages of the 2024 reference level, with pointwise 95\% HAC(8) confidence intervals. The true effect is zero, so intervals excluding zero (red) indicate failed falsification tests. Numerical results are provided in Table~S1 of the Supplement.}\label{fig:heldout}
	\end{figure}
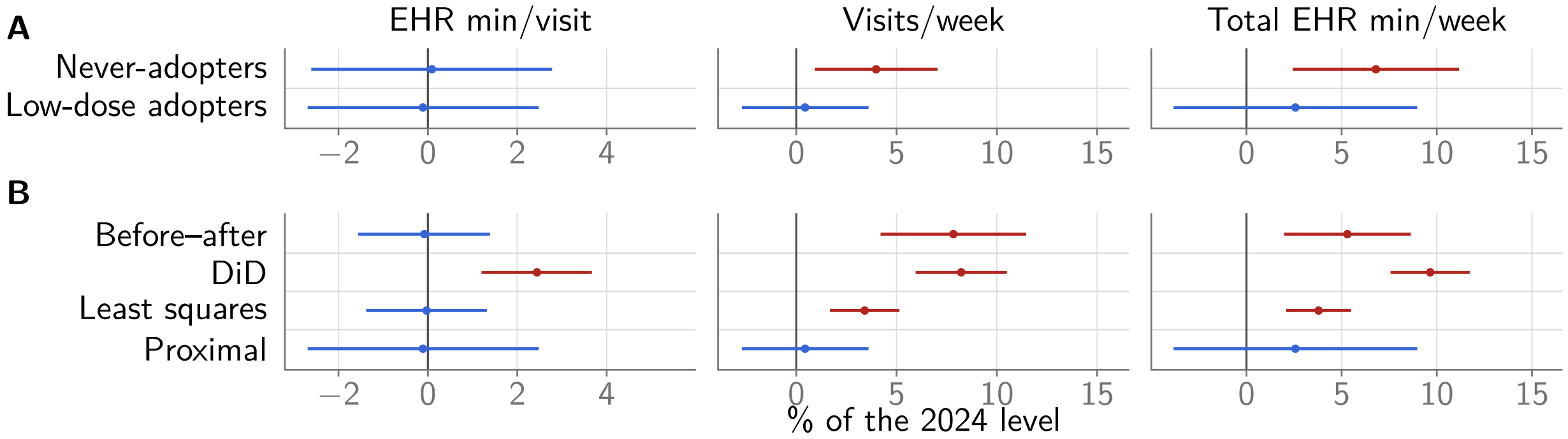

	\runhead{1. Are never-adopters suitable controls for adopters?}
	We vary the source of $W$ while retaining the same rules for $Z$, bridge fitting, and prediction. Among 782 eligible clinicians who never adopted AI during follow-up, 598 belong to 26 departments with at least five such clinicians. Applying the same department-size criterion gives 275 low-dose donors in 26 departments. For each outcome, we average observed minus predicted outcomes across evaluable weeks within clinician and then equally across clinicians. 
	Both donor pools were untreated in the held-out weeks. Even then, synthetic controls based on never-adopters underpredicted adopters’ weekly visits and total weekly	EHR time by 3.98\% and 6.80\% of the respective 2024 averages (Figure~\ref{fig:heldout}A). Both 95\% CIs excluded zero. With low-dose donors, the corresponding discrepancies were 0.44\% and 2.57\%, and both CIs included zero.
	
	The	licensing process may explain this pattern. During the initial rollout, demand for AI licenses exceeded supply. Clinicians had to opt in, and scarce early licenses were preferentially allocated to clinicians with heavy clinical workloads or substantial after-hours documentation burden. Thus, adopters and never-adopters may differ systematically in both their underlying workloads and how their workloads evolve over time, in ways that are not fully captured by our data. Low-dose adopters, having undergone a similar selection process for access to AI, may therefore provide more informative proxies for the untreated outcomes of adopting clinicians.
	
	\runhead{2. How does the proximal bridge compare with three conventional methods?}
	We compare before--after, difference-in-differences (DiD), least squares, and our method. For each outcome, we retain clinicians with at least six of the eight held-out weeks evaluable. DiD additionally requires a same-department comparison group of at least five clinicians with no recorded AI use during follow-up, which is available in 25 of the 28 departments. Let $C_{jt}$ be the weekly mean among same-department clinicians with an observed outcome that week and no recorded AI use during follow-up, and let $\bar Y_j$ and $\bar C_j$ be training means over the weeks when both outcomes are observed. Before--after predicts $\bar Y_j$ in each held-out week, and DiD predicts $\bar Y_j+C_{jt}-\bar C_j$. Least squares and our method use the same setup except that our method uses $Z$ in estimation.
	
	In Figure~\ref{fig:heldout}B, before--after and least squares failed validation for both weekly outcomes with the 95\% intervals excluding zero, and DiD failed validation for all three outcomes. In contrast, all intervals from our method include zero.  Section~L.3 of the Supplement gives alternative validation designs using the department- and clinician-specific validation windows rather than a common validation window, with results in Table~S1.

	\subsection{Extending monitoring beyond the availability of untreated donors}\label{sec:extension}
	
	We assess how the use of low-dose donors affects both the estimated effects and the duration of monitoring. 
	For EHR time per visit, we compare estimates obtained using low-dose $W$ donors and later adopters from January 6,  2025, to April 20, 2026, when the later adopters were still untreated.
	To ensure comparability, we use the same 23,253 clinician-weeks from 627 adopting clinicians under both donor selection strategies.
	
	During the overlap period, we estimated similar reductions in EHR time per visit using later adopters (0.54 minutes, 95\% CI, 0.25 to 0.83) and low-dose donors (0.56 minutes, 95\% CI, 0.21 to 0.92). Using low-dose donors also extended the monitoring window by 22 weeks, from April 27 to September 21, 2026 (Section~M.10 of the Supplement).

	\subsection{Monitoring the effects of ambient AI scribes}\label{sec:monitoring}
	
	We monitor three outcomes: EHR time per visit, visits per week, and total EHR time per week. We first summarize the estimated effects over the final 26 weeks (March 30 to September 21, 2026) and then examine how they evolve over calendar time.
	
	\runhead{Has AI reduced EHR time per visit?}\label{sec:result1}
	{The} estimated saving in visit-linked EHR time among 710 monitored clinicians at Michigan Medicine was 0.85 minutes (50.9 seconds) per visit (95\% CI, 0.47 to 1.23 minutes). Observed EHR time averaged 12.72 minutes per visit, compared with 13.56 minutes predicted for the same clinicians and weeks without AI. This estimated saving was 6.21\% of the 2024 reference level for these clinicians (13.67 minutes per visit).

	\runhead{Has AI reduced overall weekly EHR workload?}\label{sec:result2}
	Among the 746 clinicians contributing to each weekly outcome, the estimated changes were $-0.05$ visits per week (95\% CI, $-0.68$ to $0.57$) and $-2.13$ EHR minutes per week (95\% CI, $-36.12$ to $31.87$). These estimates correspond to $-0.33\%$ and $-0.41\%$ of the respective 2024 reference levels (15.71 visits per week and 521.20 EHR minutes per week). Thus, we do not find clear evidence that AI use changed either weekly outcome.
	
	One possible interpretation is that ambient AI scribes free up time otherwise spent on documentation, allowing clinicians to redirect that time toward other clinical activities within the EHR, such as reviewing test results and responding to patient messages. Such a redistribution of time could itself represent an intended benefit of ambient AI scribes, even without a reduction in total EHR time. Future studies could use more granular EHR activity measures, such as time spent on notes as recorded by Epic Signal, alongside measures of note length and time spent on other EHR activities, to better understand how clinicians reallocate their time.
	
\begin{figure*}[!h]
		\centering
		\includegraphics[width=\linewidth]{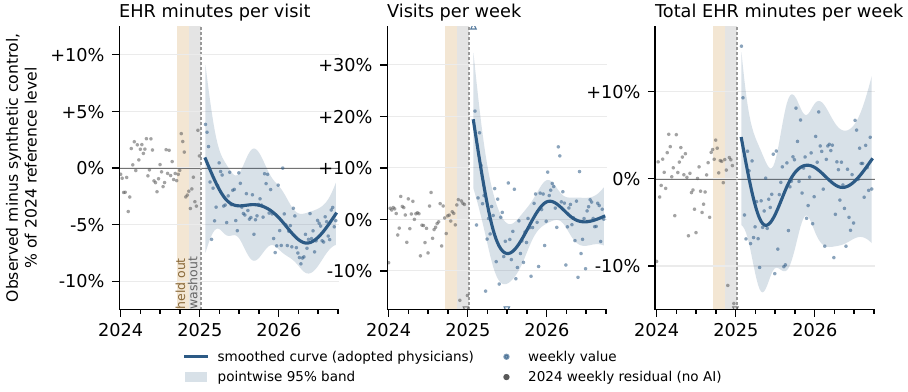}
		\caption{Calendar-time monitoring with smoothed effect curves using first-eight-week low-dose donors. Weekly contrasts (blue dots) are averaged among clinicians who have adopted AI and have an observed outcome and a proximal prediction, and are expressed as percentages of the outcome-specific 2024 reference levels of the monitored cohort (13.90 minutes per visit, 15.71 visits per week, and 521.32 total EHR minutes per week, as defined in Section~M.4 of the Supplement). Solid curves are obtained by equal-week least-squares projection of the weekly contrasts onto a natural cubic spline basis with interior knots at May 1 and September 1, 2025, and January 1 and May 1, 2026, with pointwise 95\% HAC(8) confidence bands. The fitting period covers 87 weeks, from January 27, 2025, the first week with at least 20 contributing adopters, to September 21, 2026. Gray dots represent weekly mean residuals under the bridges fitted through September 9, 2024, before any AI use. The shaded vertical bands indicate the held-out and washout windows, and the dotted vertical line marks the first adoption. Weekly values outside the plotting range are shown as open triangles at the plot boundaries.}
		\label{fig:curves}
	\end{figure*}

	\runhead{How have the effects evolved over calendar time?}\label{sec:result3}
	The calendar-time analysis uses clinician-weeks with an observed outcome and a proximal prediction. For each calendar week, we average the estimated effects among clinicians who have started using AI and have both an observed outcome and a prediction. Figure~\ref{fig:curves} displays the calendar-time effect curves smoothed using natural cubic splines, from the first week in which at least 20 adopters contribute (January 27, 2025) to September 21, 2026 (87 weeks). Effects are expressed as percentages of the corresponding 2024 reference levels, with pointwise 95\% confidence intervals.

	The reduction in EHR time per visit emerged during 2025 and persisted throughout 2026. The estimated effect was $-3.34\%$ (95\% CI, $-6.38\%$ to $-0.31\%$) in the week of July 7, 2025, and remained approximately between $-4\%$ and $-7\%$ throughout 2026, with pointwise confidence intervals excluding zero in every week from November 10, 2025, onward. In contrast, neither weekly outcome exhibited a sustained change. The pointwise confidence intervals for total weekly EHR time included zero in every week. Although visits per week showed a temporary decline in July 2025, the confidence intervals included zero from September 2025 onward.

	\runhead{Interpreting the estimates.} 
	Our main analysis uses low-dose donors. They used the ambient AI scribe in 6.4\% of their encounters over the final 26 monitoring weeks. Under the conditions of Theorem~\ref{thm:npid}, which requires a bridge for the untreated outcome proxies $W_{jt}(0)$,  donors' AI use may introduce approximation error during monitoring and bridge estimation for late-adopters. 
	We assess sensitivity to donor AI use in Section~\ref{sec:extension} and Section~M.10 of the Supplement. Under the alternative conditions of Theorem~\ref{thm:observed}, which requires a bridge for the observed outcome proxies $W_{jt}$, the same contrast identifies the causal effect exactly, regardless of donor dose. Both interpretations assume correct specification of the linear bridge used in our analysis.

	\subsection{Sensitivity analyses}\label{sec:sensitivity}
	
	The main findings were qualitatively unchanged when we varied the bridge training cutoff, the random sequences of department selections, the HAC bandwidth, and the clinician inclusion criterion. Across these analyses, the estimated effect on EHR time per visit was consistently negative, whereas there was no clear evidence of changes in either weekly outcome. Details are provided in Tables~S6 and~S7 and Section~M.3 of the Supplement.
	
	For calendar-time monitoring, we considered an alternative aggregation that additionally includes clinicians who have not yet adopted AI, assigning them zero effects before adoption. This alternative curve captures both the effect among adopters and the pace of AI rollout. Missing post-adoption outcomes or predictions were not assigned zero effects. We also varied the number of spline knots and the weights used in the spline projection. The alternative analyses did not change our interpretation of the calendar-time patterns. Details are provided in Sections~M.4 and~M.5 of the Supplement.

	\section{Discussion}\label{sec:disc}
	In this paper, we have developed a proximal causal inference approach to post-deployment monitoring of healthcare AI in settings with staggered adoption, continuous exposure, and no guarantee of suitable untreated controls. 
	A key feature of our approach is \emph{asymmetric proxy availability}: treatment-confounding proxies are needed only for pre-adoption bridge training, whereas outcome-confounding proxies are needed throughout monitoring.
	This asymmetry allows clinicians who have already adopted AI by the time monitoring begins to contribute their pre-adoption outcomes as treatment-confounding proxies. When all clinicians eventually adopt AI and no clean controls remain, we establish two approaches to continued monitoring. Under a bridge for untreated proxies, using low-dose donors can limit approximation error when the effects of AI on donor outcomes are small at low doses (Theorem~\ref{thm:npid}). Under a bridge for observed proxies, exact identification is possible regardless of donor dose (Theorem~\ref{thm:observed}).
	
	In the application to ambient AI scribes, EHR time per visit was 50.9 seconds lower than predicted by the synthetic controls over the final 26 weeks of the study (6.2\% of the 2024 reference level), whereas we found no clear evidence of a change in weekly visit volume or total weekly EHR time. This modest reduction in EHR time per visit is consistent in direction with findings from a recent multisite comparison of adopters with concurrent non-adopters \citep{rotenstein2026changes}. 
	
	In our falsification tests, the bridge fitted with never-adopters underpredicted both weekly outcomes, whereas the bridge fitted with low-dose adopters passed all three checks (Figure~\ref{fig:heldout}A). Each conventional method yielded a statistically significant nonzero contrast for at least one outcome, whereas the proximal estimates were not significantly different from zero for any of the three outcomes. However, the relatively wide proximal confidence intervals warrant caution in interpreting these validation results. For health systems, the practical lesson is that the common comparison of adopters with concurrent	non-adopters can be biased when access to AI is allocated by workload and by choice, and that a falsification test in a pre-adoption window is an inexpensive way to detect this issue before monitoring begins.
	
	There are several limitations. First, the assumptions underlying proximal identification are not fully testable. Different specialties may have different time trends, and a bridge learned before adoption may no longer be valid following changes in clinic staffing or workflows. Concurrent deployment of other AI tools may further complicate causal attribution.
	Second, low AI use does not necessarily imply a small treatment effect, and selecting donors based on their first eight weeks of AI use does not guarantee that their subsequent use remains low. Although our main analysis uses the same low-dose donors throughout monitoring, future work could adapt donor selection to the stage of rollout. 
	Third, we model treatment as a contemporaneous dose rather than a treatment history. Clinicians may learn to use the scribe more effectively over time, and past AI use may alter subsequent workflows even in weeks when AI is not used. 
	Fourth, our framework allows for interference among clinicians within the same department because potential outcomes are defined by holding other clinicians' AI use at their observed levels, and proxies are constructed exclusively from other departments. However, interference across departments remains possible and could violate Assumption~\ref{ass:np2} if a focal clinician's AI use affects the outcomes in other departments used to construct the proxies. Fifth, our study population comprises established physicians in sufficiently large departments of a single health system. The findings may therefore not generalize to newly employed physicians, other professional roles, or other health systems.
	Despite these limitations, the proposed framework provides a principled approach to post-deployment monitoring of healthcare AI using routinely collected EHR data, particularly in settings where randomized trials are no longer feasible and suitable untreated controls may vanish. 
	
	Several directions for future research are worth pursuing. Extending the framework to longitudinal dose histories with treatment-confounder feedback \citep{ying2023proximal} would allow us to account for learning and carryover effects. Doubly robust estimation \citep{cui2020semiparametric,qiu2024doubly}, partially pooled bridge estimation across clinicians, and anytime-valid sequential inference are also promising directions, although their validity in the presence of contaminated, time-varying proxies remains to be established. Another direction is data-adaptive proxy selection based on similarity in baseline characteristics (e.g., pre-adoption visit volume) or temporal co-movement in outcomes, rather than random selection from eligible donors. Sample splitting with temporally separated blocks could separate proxy selection from bridge estimation, with counterfactual predictions averaged across splits. Beyond these methodological extensions, future work should broaden the scope of post-deployment monitoring to other important outcomes, including the accuracy of AI-generated notes, clinician burnout, and patient health outcomes.
	
	\begin{spacing}{1.5}
		\section*{Supplementary materials}
		The supplement contains proofs of all theoretical results, the dose-specific estimand, a conformal procedure, and additional empirical analyses. %
		\section*{Data availability statement}
		The analysis uses clinician-level operational EHR data from Michigan Medicine. The University of Michigan Institutional Review Board determined that this study was not regulated as human subjects research (HUM00302927). Access is subject to institutional permissions.
		\section*{Disclosure statement}
		The authors declare no competing interests.
		The authors used ChatGPT (OpenAI) and Claude (Anthropic) to assist with language editing and code development. The authors reviewed and verified all AI-assisted outputs, confirmed the originality and accuracy of the manuscript, and take full responsibility for its content.
		\setlength{\bibsep}{0.75pt}
		
		\bibliographystyle{plainnat}
		\bibliography{references}
	\end{spacing}
\end{document}